# Demixing and Stepwise Crystallization in a Binary Colloidal System Driven by Critical Casimir Force

Li Tian*,[1] Ji Cai,[1] Clemens Bechinger,[2] and Bo Li*[3]

*1)Department of Physics, Wenzhou University, Wenzhou, 325000, P.R. China*
*2)Fachbereich Physik, Universität Konstanz, 78464 Konstanz, Germany*
*3)The Institute for Advanced Studies, Wuhan University, Wuhan 430072, P. R. China.*

(*Electronic mail: li.tian@wzu.edu.cn, libo@whu.edu.cn)

Multicomponent organization is governed by interparticle interactions, yet resolving how demixing couples to crystallization at the single-particle level remains challenging, particularly for equal-sized particles distinguished only by surface chemistry. Here we show that critical Casimir forces in a critical water–$C_{12}E_5$ (pentaethylene glycol monododecyl ether) solvent drive chemically selective demixing and stepwise crystallization in a binary colloidal mixture of equal-sized silica ($SiO_2$) and carboxyl-functionalized melamine resin (MF-COOH) spheres. The CCFs are unique because their strength and range can be continuously tuned by temperature. Despite their nominally similar hydrophilicity, the two species demix via like-attraction and unlike-avoidance (or significantly weaker attraction) interactions, indicating an asymmetric boundary condition with and without –COOH groups. Following demixing, both species crystallize through a dense-liquid intermediate. The pathway is quench-rate dependent: slow quenching produces dense liquid-like clusters that crystallize from the interior outward, whereas rapid quenching generates small crystallites that merge directly. Direct quenching to the same final temperature yields convergent final states, whereas stepwise equilibration versus direct quenching traps distinct metastable states. Both this history-dependent metastability and the ultraslow structural relaxation indicate that the final state lies deep inside a two-phase region rather than near critical conditions. The structure depends on area fraction: low area fractions yield isolated pure-component crystallites, intermediate area fractions produce bijel-like structures, and high area fractions lock the species into a kinetically arrested colloidal alloy. These results establish a route to species-specific critical Casimir forces and pathway-dependent crystallization, and offer a design principle for programming structure, composition, and aging in multicomponent colloids through surface chemistry and thermal history.

## I. INTRODUCTION

The macroscopic organization of multicomponent systems is governed by the interparticle interactions, which determines whether a mixture remains mixed[1], demixed[2–4], or crystallized[5–8], eutectic[9,10], or alloy-like domains[11]. In real systems, demixing often precedes crystallization through a dense liquid intermediate that acts as a precursor[12,13]. In atomic and molecular systems, quench depth and quench rate control whether a system enters nucleation-and-growth, spinodal decomposition, or an arrested state, but both the single-particle dynamics and the microscopic pathways of these transitions are generally not directly accessible because of the fast timescales and nanometric length scales involved.

Colloidal suspensions offer a versatile platform in which individual particles can be imaged and their interactions tuned, making them excellent model systems for studying phase behavior[14–23]. In binary colloids, size asymmetry and depletion attraction drive demixing and fractionation, producing eutectic crystals, fluid–crystal coexistence, and component fractionation[5,6,9,24]. Tuning interparticle interactions *in situ*—via light, electric fields, Critical Casimir force (CCF) and other methods—can also drive demixing in binary colloids[2–4]. A nonclassical two-step route, in which an amorphous precursor precedes crystal nucleation, has also been observed in binary colloids[8]. Arrested demixing can further produce bijel-like interpenetrating structures, in which each species forms its own percolating network[25]. Quench rate and depth control the local structure, crystallinity, and dynamical arrest of colloidal gels: fast quenches yield kinetically trapped metastable states, whereas slow quenches allow local equilibration[26–29]. However, a colloidal model that combines equal-sized particles, purely surface-chemical contrast, thermodynamically tunable interactions, and controlled quench depth and rate—while allowing demixing followed by crystallization to be tracked at the single-particle level—is still lacking.

CCFs offer a route to such a colloidal model because their strength and range can be tuned in situ by temperature, without changing the suspension composition. This tunability has been used to drive reversible gas–liquid–solid transitions[30], reversible colloidal aggregation and morphological control[31–33], aggregation or gelation[34] and glass surface melting[35]. In addition, the sign of the force is set by the surface boundary conditions: surfaces with the same adsorption preference attract, whereas surfaces with opposite preferences repel, as established by direct force measurements[36] and theoretically explained[37,38]. This boundary-condition control has been exploited to drive colloidal–colloidal demixing in binary mixtures with opposite adsorption preferences[3], to self-assemble colloidal chains by selectively modifying the two ends of ellipsoidal particles[39], to localize particles on chemically patterned substrates[40], to counteract Casimir–Lifshitz attraction via repulsive critical Casimir forces for temperature-controlled levitation above functionalized patterned surfaces[41], and, very recently, to assemble binary colloidal alloys with particle-pair-specific interactions[11]. In water–2,6-lutidine, however, the correlation length is only around 0.18 nm[36], so the CCF is intrinsically weak and appreciable only within a 1 ℃ window below critical point $T_c$, making systematic quench-depth and quench-rate experiments with controlled interaction strength experimentally challenging.

Recently, water–$C_{12}E_5$ (pentaethylene glycol monododecyl ether) has emerged as a new critical solvent providing finely tunable, longer-ranged CCF[35,42], its correlation length is about an order of magnitude larger than that of water–2,6lutidine, which expands the tunable temperature window of critical Casimir attraction from about 1 ℃ to about 7 ℃ increments[36,42]. This larger correlation length and wider temperature window greatly increase the feasibility of thermodynamically driven quench experiments. Crucially, approaching the critical point increases not only the strength but also the range of the critical Casimir attraction. Both effects should profoundly influence particle aggregation and subsequent rearrangement within clusters, providing a natural motivation to systematically investigate both quench depth and quench rate. As a nonionic surfactant, $C_{12}E_5$ replaces the conventional hydrophilic/hydrophobic boundary condition with one governed by its adsorption density on chemically distinct surfaces, which is not known a priori. This allows species-specific critical Casimir interactions even between particles of similar hydrophilicity. Hydrophobic surfaces, by contrast, would introduce strong hydrophobic attraction and irreversible aggregation, so water–$C_{12}E_5$ is well suited for studying demixing and crystallization, especially their microscopic kinetics and non-equilibrium pathways.

In this work, we study demixing in equal-sized silica ($SiO_2$) and carboxyl-functionalized melamine resin (MF-COOH) spheres in critical water–$C_{12}E_5$. Matching diameters eliminates size asymmetry, leaving surface chemistry as the sole differentiator. To prepare the samples, the particles were washed and redispersed in a 1.2 wt% aqueous $C_{12}E_5$ solution[42], mixed at the desired composition (1:1, 1:2, or 2:1), and injected into a rectangular glass capillary (inner height 100 $\mu$m) that was then sealed with epoxy. Because the particles are denser than the aqueous medium and are attracted to the bottom glass substrate, they sediment into a quasi-two-dimensional layer near the substrate, enabling single-particle imaging. Two temperature protocols were used. For equilibrium measurements, the sample was heated stepwise from 24 ℃ to 31 ℃ in 0.5 or 1 ℃ increments; at each target temperature, the system was held for at least 1 h to reach thermal equilibrium before video recording. For non-equilibrium measurements, the sample was heated directly to 30 ℃ at controlled rates of 0.1, 0.5, 1.0, or 1.5 ℃/min, and video recording began immediately upon heating and continued for at least 1 h after the target temperature was reached. Trajectories of the particles are tracked by claasical video microscopy method[43]. More details regarding sample preparation and data analysis can be found in **Methods**. The temperature offset is defined as $\Delta T = T_c - T$, where $T_c \approx 32$ ℃ is the solvent critical temperature; a smaller $\Delta T$ means a temperature closer to $T_c$ and thus a stronger critical Casimir interaction.

We observe chemically selective demixing despite similar hydrophilicity: like particles attract and unlike particles repel (or with weaker attraction) (Fig. 1), implying an asymmetric boundary condition with and without –COOH groups. After demixing, both species crystallize via a two-step pathway: dense liquid clusters form first and then crystallize (Fig. 2). The effect of quenching rate, processing history, and ultraslow structural relaxation on both final states and kinetic pathways are subsequently investigated (Fig. 3–5). Formation of bijel-like and dynamical arrest alloy structures are discussed (Fig. 5 and 6). These results establish a route to species-specific CCF and pathway-dependent crystallization in multicomponent colloids.

# II. RESULTS

## A. Chemically Selective Phase Separation Driven by CCF

We observed demixing behavior of the binary colloidal mixture as the temperature approaches the solvent critical point. Fig. 1a–d presents representative bright-field microscopy images of the $n_{\text{SiO2}}$:$n_{\text{MF-COOH}}$ = 1:1 mixture at different temperature offsets from the critical temperature, $\Delta T = T_c - T$ (Supplemental Video 1). At $\Delta T = 7$ K, both particle species are uniformly dispersed. As the temperature approaches the critical point, $SiO_2$ and MF-COOH particles begin to aggregate locally ($\Delta T = 4$ K), exhibiting hallmark liquid-liquid phase separation through spinodal decomposition[44]. With further decrease in $\Delta T$, the aggregation intensifies, and both species form well-defined pure-component clusters with pronounced like-particle enrichment—$SiO_2$ with $SiO_2$ and MF-COOH with MF-COOH—while heterotypic mixing is strongly suppressed. The same behavior is observed at other composition ratios ($n_{\text{SiO2}}$:$n_{\text{MF-COOH}}$ = 1:2 and 2:1), as shown in Fig. 1e,f and Fig. A1a–h, demonstrating that chemically selective aggregation is a general phenomenon.

To quantify the demixing, we computed the radial distribution functions $g(r)$ for like pairs ($SiO_2$–$SiO_2$ and MF-COOH–MF-COOH) and unlike pairs ($SiO_2$–MF-COOH) (Eq. (1) and (2)). As shown in Fig. 1g,h, the first-peak heights of $g_{\text{SiO2–SiO2}}(r)$ and $g_{\text{MF-COOH–MF-COOH}}(r)$ increase monotonically as the temperature approaches $T_c$, indicating strengthening like-particle attraction. In contrast, the first-peak height of $g_{\text{SiO2–MF-COOH}}(r)$ decreases with increasing temperature and drops below unity at $\Delta T \approx 3.5$ K (Fig. 1i), providing strong indication for effective repulsion between unlike particles. These results unambiguously demonstrate effective like-particle attraction and unlike-particle avoidance (or significantly weaker attraction).

The temperature dependence of the first-peak heights is summarized in Fig. 1j. As $\Delta T$ decreases toward $T_c$, the first-peak heights of $g_{\text{SiO2–SiO2}}(r)$ and $g_{\text{MF-COOH–MF-COOH}}(r)$ increase monotonically, while that of $g_{\text{SiO2–MF-COOH}}(r)$ decreases and drops below unity at $\Delta T \approx 3.5$ K. This confirms the strengthening of like-particle attraction and the emergence of unlike-particle repulsion. To further quantify local phase separation, we define the intensity of segregation $I$ as the fraction of like-neighbor contacts among all nearest-neighbor contacts, $I = (N_{\text{AA}} + N_{\text{BB}})/(N_{\text{AA}} + N_{\text{BB}} + N_{\text{AB}})$, where $N_{\text{AA}}$, $N_{\text{BB}}$, and $N_{\text{AB}}$ are the numbers of like and unlike neighbor contacts. As shown in Fig. 1k, $I$ increases toward unity as $\Delta T$ decreases for all three composition rati-os, confirming enhanced spatial demixing. Separately, to characterize accompanying aggregation and crystallization for each species, we measure the aggregation intensity $A$ and the number of particles $N$ with local sixfold bond-orientational order parameter $|\psi_6| > 0.8$ (Eq. (6)). $A$ defined as the ratio of particles in like-particle clusters $N_{\text{agg}}$ to total particles $N_{\text{total}}$ of that species, $A = N_{\text{agg}}/N_{\text{total}}$, where $N_{\text{agg}}$ and $N_{\text{total}}$ denote the numbers of particles in same-species clusters and of that species, respectively; $A_{\text{agg}}$ ranges from 0 (dispersed) to 1 (fully aggregated). As shown in Fig. 1l, both $A$ and $N$ increase as $\Delta T$ decreases, indicating that aggregation and crystallization occur concurrently with demixing. Notably, $SiO_2$ aggregation and hexagonal ordering occur at higher $\Delta T$ (earlier) than MF-COOH, indicating that the two species aggregate asynchronously— silica leads, MF-COOH follows.

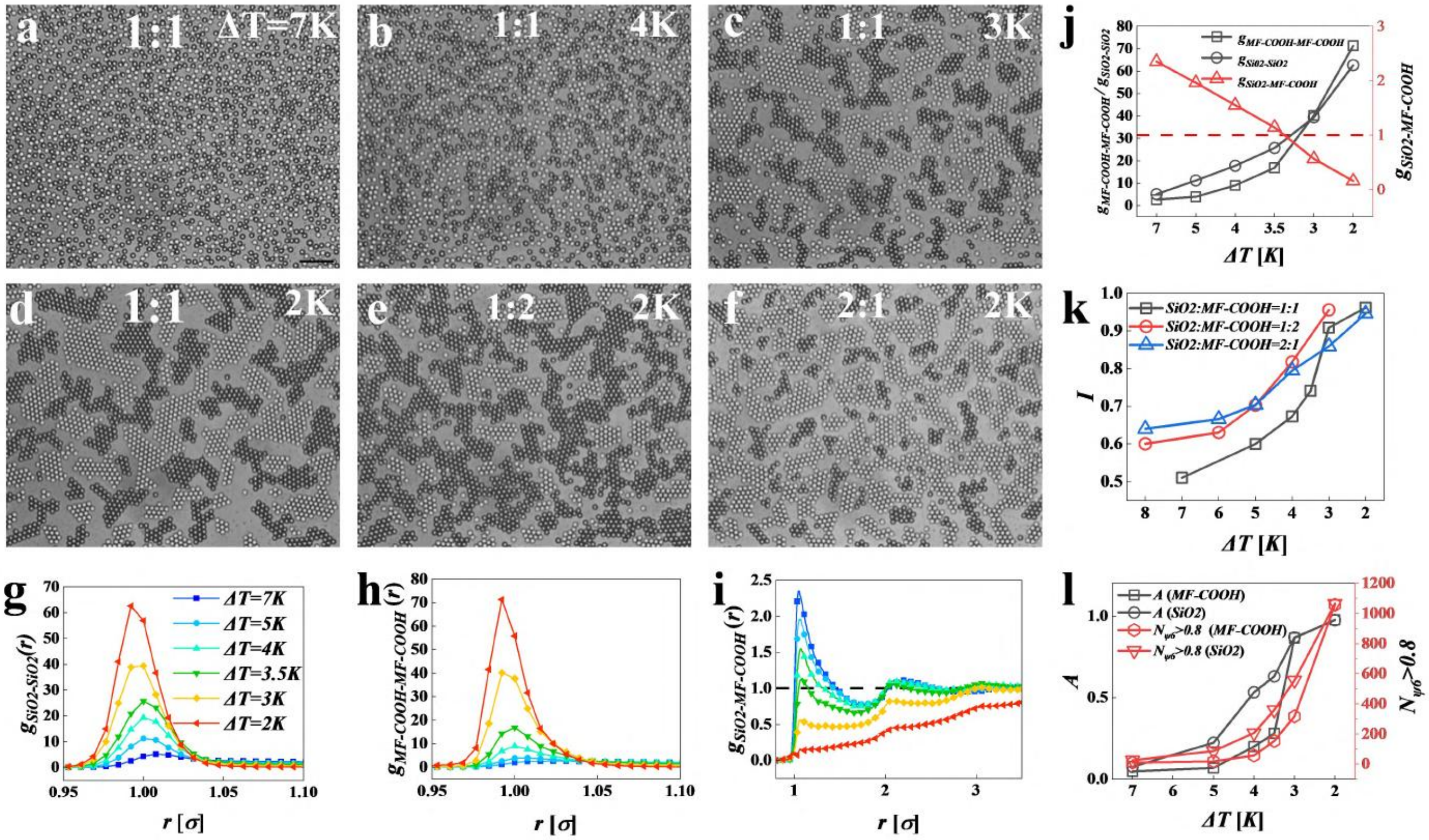

**FIG. 1.** Structure and phase separation characteristics of the $SiO_2$/MF-COOH mixed colloidal system at different temperatures and composition ratios. (a–d) Bright-field microscopy images of the $n_{\text{SiO2}}$:$n_{\text{MF-COOH}}$ = 1:1 mixture with area fraction 0.45 at ΔT = 7, 4, 3, and 2 K, where white spheres are $SiO_2$ and dark-rimmed spheres are MF-COOH. As the temperature approaches the critical temperature, the mixed system demixes into pure-component clusters that subsequently crystallize. (e–f) Bright-field images at ΔT = 3 K for $n_{\text{SiO2}}$:$n_{\text{MF-COOH}}$ = 1:2 and 2:1, respectively, showing demixing and pure-component crystallization at different composition ratios. (g–i) Radial distribution functions for like pairs $g_{\text{SiO2–SiO2}}(r)$ (g), $g_{\text{MF-COOH–MF-COOH}}(r)$ (h), and unlike pairs $g_{\text{SiO2–MF-COOH}}(r)$ (i). (j) First-peak height of the radial distribution functions as a function of temperature. Like-particle peak heights increase as the temperature approaches the critical temperature, while the unlike-particle first peak decreases and drops below unity at ΔT ≈ 3.5 K, indicating like-particle attraction and unlike-particle repulsion (or weaker attraction). (k) Intensity of segregation I as a function of temperature for different composition ratios. (l) Aggregation intensity A and the number of particles N with local sixfold bond-orientational order parameter $|\psi_6| > 0.8$ as functions of temperature, showing that $SiO_2$ aggregates prior to MF-COOH. Dashed lines in (i) and (j) correspond to $g_{\text{SiO2–MF-COOH}}(r) = 1$. Scale bar: 20 μm.

The generality of chemically selective demixing is confirmed by varying composition ratio. Bright-field images at $\Delta T = 2$ K for $n_{\text{SiO2}}$:$n_{\text{MF-COOH}}$ = 1:2 and 2:1 (Fig. 1e,f) and full temperature series (Fig. A1a–h) show the same behavior: as $T$ approaches $T_c$, the mixture demixes into pure-component clusters. Radial distribution functions are qualitatively identical across ratios: like-pair first-peak heights increase as $\Delta T$ decreases, while the unlike-pair first peak decreases and falls below unity (Fig. A1i,j), indicating that like-particle attraction and unlike-particle repulsion (or weaker attraction) persist regardless of ratio. The asynchronous sequence—silica leading, MF-COOH following—is also preserved, as shown by aggregation intensity $A$ and the number of particles $N$ with $|\psi_6| > 0.8$ (Fig. A1k,l). As composition deviates from 1:1, demixing onset shifts to lower temperature (larger $\Delta T$), as shown by $I$ (Fig. 1k) and aggregation/crystallization curves (Fig. 1l and Fig. A1k,l). This shift indicates that species balance tunes the demixing temperature via effective interactions and packing constraints, while preserving the chemically selective mechanism.

## B. Two-Step Crystallization: Dense Liquid Clusters Precede Crystallization

We next examine the kinetic pathway at different temperatures, defined as the sequence of structural states traversed as the system equilibrates at fixed $\Delta T$. Fig. 2a–f presents real-space colormaps of local area fraction $\rho$ (Eq. (4)) and local sixfold bond-orientational order parameter $\psi_6$ for the 1:1 mixture at $\Delta T$ = 7, 5, 4, 3.5, 3, and 2 K (Supplemental Video 2). Particles with $\rho > 0.5$ are marked as high-density liquid, and those with $\psi_6 > 0.8$ as crystalline. Green, light blue, and dark blue represent $SiO_2$ with low density, high density, and crystalline order, respectively; yellow, orange, and red represent MF-COOH with the same three states. Two major observations emerge. First, as $\Delta T$ decreases, the system follows a homogeneous liquid → dense liquid → crystal pathway: high-density regions appear before significant crystalline order, and crystalline regions then emerge and grow within them. Second, $SiO_2$ aggregates and crystallizes prior to MF-COOH, consistent with the asynchronous behavior in Fig. 1l and Fig. A1k,l.

To quantitatively confirm the homogeneous fluid → dense liquid → crystal pathway observed in real space, we plot the number fractions of particles with $\rho > 0.5$ and $\psi_6 > 0.8$ as functions of $\Delta T$ in Fig. 2g. The fraction of high-density particles increases earlier and remains higher than that of crystalline particles throughout the transition, unambiguously demonstrating the “density-first, order-second” sequence. Fig. 2h shows the susceptibility of the local area fraction, $\chi_\rho$ (Eq. (5)), and of the sixfold order parameter, $\chi_6$ (Eq. (7)), as functions of temperature. Both exhibit sharp peaks— $\chi_\rho$ at $\Delta T \approx 4$ K and $\chi_6$ at $\Delta T \approx 3.5$ K—identifying two separate transitions: the homogeneous liquid → dense liquid transition and the dense liquid → crystal transition, respectively. Again, the densification transition occurs first, confirming that crystallization proceeds through a transient dense-liquid-like structural intermediate.

To investigate how the two-step pathway depends on composition ratio, we define $\Delta T_2$ as the temperature window between the cluster-formation point and the crystallization point, where each point corresponds to a normalized survival time of unity for dense-liquid clusters and crystalline particles, respectively (Fig. A2). $\Delta T_2$ thus directly measures the separation between densification and crystallization for each species.

The two-step pathway holds for both species at all composition ratios ($\Delta T_2 > 0$ in all cases (Fig. 2i)). However, $\Delta T_2$ trends oppositely for the two species: $\Delta T_2(SiO_2)$ decreases as the $SiO_2$ fraction decreases from 2:1 to 1:2, whereas $\Delta T_2$(MF-COOH) increases over the same range. This is consistent with the majority species experiencing a wider temperature window for densification before crystallization: when $SiO_2$ is the majority (2:1), its clusters form earlier and coarsen over a broader range before crystallization, whereas the minority MF-COOH forms clusters later and crystallizes soon afterward; the reverse holds at 1:2. Thus, the local concentration set by composition controls the temperature separation between densification and crystallization, while the two-step sequence itself remains robust.

To quantify the asynchrony between species, we define $\Delta T_1$ as the difference between the crystallization points of $SiO_2$ and MF-COOH, where each crystallization point is the temperature at which the normalized survival time of crystalline particles reaches unity (Fig. A2a); $\Delta T_1 > 0$ indicates that $SiO_2$ crystallizes at larger $\Delta T$ (lower temperature) and thus leads. This asynchrony holds for all ratios, but $\Delta T_1$ is more complex: it is largest at 2:1 ($\approx 2$ K), drops to 0.5 K at 1:1, and rises to about 1 K at 1:2 (Fig. 2i, black curve). This suggests a competition between composition-driven promotion of the majority species and intrinsic species-specific interaction strengths: at 2:1, abundant $SiO_2$ strongly favors its crystallization; at 1:1, the balanced species have nearly identical crystallization temperatures; at 1:2, although the MF-COOH majority promotes its crystallization, $SiO_2$ still leads due to stronger self-attraction, so the intrinsic lead is partially offset but not eliminated.

## C. Quenching-Rate-Dependent Crystallization Pathways

Having examined equilibrium pathways at fixed temperatures, we now turn to the non-equilibrium response, focusing on how structure and dynamics evolve with time under different quenching rates at the same quenching depth. Fig. 3a,b presents time-series colormaps at two representative rates: 0.1 ℃/min (slow) and 1.5 ℃/min (rapid) (Supplemental Video 3). Blue and red particles track a typical $SiO_2$ and MF-COOH cluster formation, respectively. At 0.1 ℃/min (Fig. 3a), $SiO_2$ particles first aggregate into dense liquid-like clusters, which then crystallize from the interior outward, and small clusters coalesce into larger crystallites. In contrast, at 1.5 ℃/min (Fig. 3b), $SiO_2$ particles directly form small crystallites of 5–10 particles with little discernible liquid precursor; these merge into larger ones. MF-COOH particles follow a similar assembly pathway for both quenching rates. Thus, the slow and rapid pathways follow distinct sequences: homogeneous fluid → dense liquid → crystal versus homogeneous liquid → crystallites → merged large crystal.

To quantify these pathways, we analyze the aggregation kinetics for both species. Fig. 3c plots the average cluster size $N_{\text{avg}}(cluster)$, cluster number $num(cluster)$, and relaxation time $\tau$ versus time for $SiO_2$ at both rates; Fig. A3 shows the same for MF-COOH. At 1.5 ℃/min, the $num(cluster)$ is higher and the $N_{\text{avg}}(cluster)$ increases more steeply than at 0.1 ℃/min, indicating that rapid quenching generates many small crystallites that grow quickly. Concurrently, the relaxation time grows faster at higher quenching rate, signaling more rapid dynamical arrest. Fig A3a shows the same for MF-COOH: the rapid pathway produces more numerous, smaller clusters and faster dynamical freezing, consistent with direct crystallite formation. In both cases, when $num(cluster)$ decreases, $N_{\text{avg}}(cluster)$ rises markedly, reflecting coalescence; however, at 1.5 ℃/min, the higher cluster number and steeper growth confirm that the system bypasses the extended liquid precursor stage and forms small crystallites that merge directly.

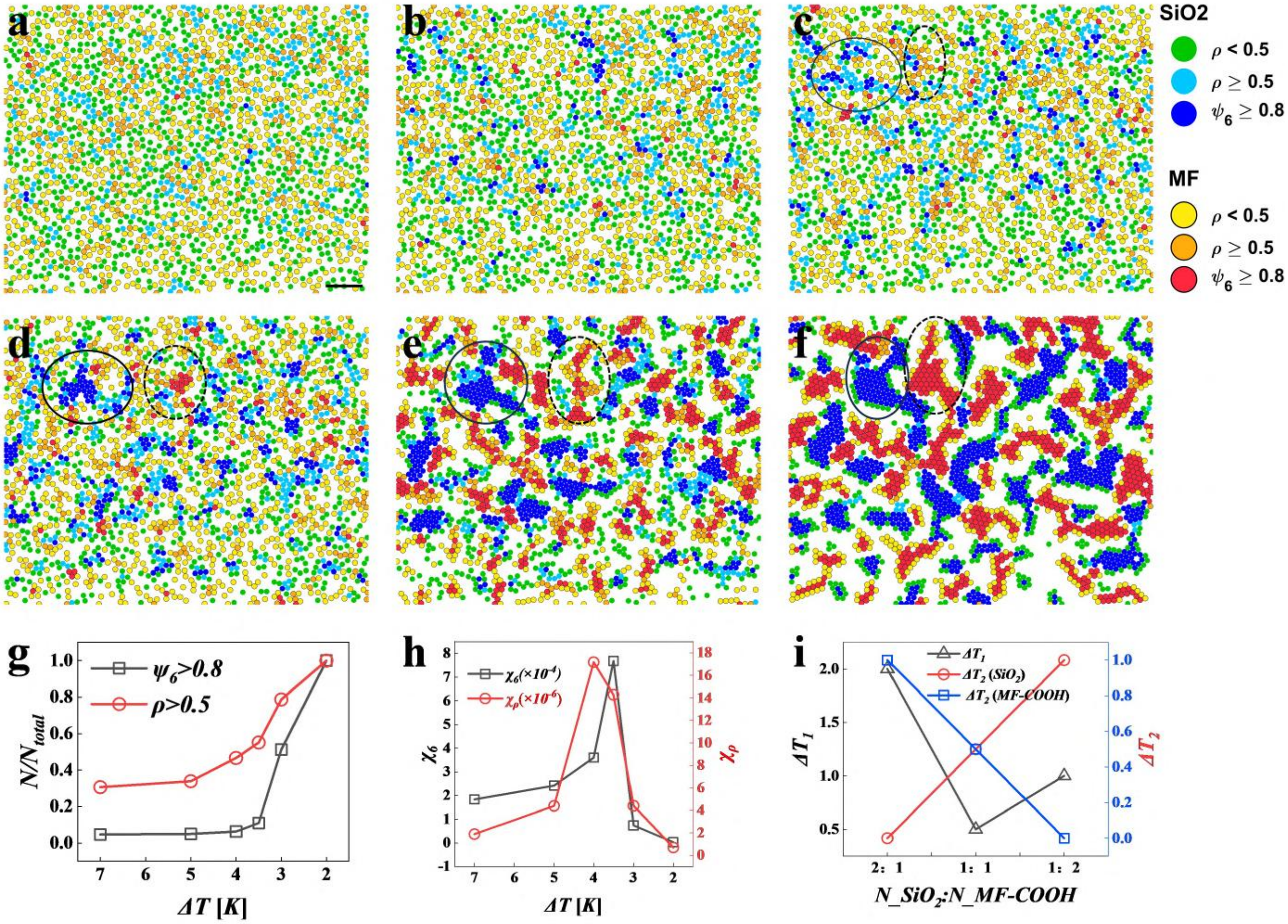

**FIG. 2.** Two-step crystallization pathway: dense liquid formation precedes crystallization after demixing. (a–f) Colormaps of local area fraction $\rho$ and local sixfold bond-orientational order parameter $\psi_6$ at $\Delta T = 7, 5, 4, 3.5, 3$, and 2 K for $n_{SiO_2}:n_{MF\text{-}COOH} = 1:1$ with area fraction 0.45. Particles with $\rho > 0.5$ are marked as high-density liquid, and those with $\psi_6 > 0.8$ are marked as crystalline. Green, light blue, and dark blue represent $SiO_2$ particles with $\rho < 0.5$, $\rho > 0.5$, and $\psi_6 > 0.8$, respectively; yellow, orange, and red represent MF-COOH particles with $\rho < 0.5$, $\rho > 0.5$, and $\psi_6 > 0.8$, respectively. In (c–f), solid-line boxes mark a typical $SiO_2$ cluster and dashed-line boxes mark a typical MF-COOH cluster. (g) Number fractions of particles with $\rho > 0.5$ and $\psi_6 > 0.8$ as functions of $\Delta T$. The fraction of high-density particles increases earlier and remains higher than that of crystalline particles, demonstrating that the system forms dense liquid clusters before crystallization. (h) Susceptibility of the local area fraction, $\chi_\rho$, and of the sixfold order parameter, $\chi_6$, as functions of temperature, showing sharp peaks at $\Delta T = 4$ K and 3.5 K, respectively, identifying the two transition temperatures. (i) Temperature differences as functions of composition ratio: $\Delta T_1$ (left axis) is the difference between the crystallization onsets of $SiO_2$ and MF-COOH; $\Delta T_2$ (right axis) is the difference between crystallization and dense-liquid formation. The horizontal axis is the number ratio of $SiO_2$ to MF-COOH. Scale bar: 20 μm.

To build a semi-quantitative physical picture of these distinct pathways, we analyze the characteristic time scales that govern the freeze–rearrange competition (Fig. 3 and Fig A3). We define three key timescales: the quenching time $t_{quench}$ (the time required to reach the target temperature), the characteristic aggregation and crystallization times $t_{agg}$ and $t_{cryst}$, corresponding to the times of fastest structural change (the first peaks in the time derivatives of the high-density ($\rho > 0.5$) and crystalline ($\psi_6 > 0.8$) fractions, respectively (Fig A3f). As shown in Fig. 3e, both $t_{agg}$ and $t_{cryst}$ decrease with increasing quench rate. Furthermore, we use the Brownian diffusion time $a^2/D$ extracted from quasi-equilibrium windows (Fig. 3d) as a lower-bound baseline for the local structural rearrangement time $t_{rearr}$. This baseline closely matches $a^2/D$ calculated from independent isothermal equilibrium measurements (Fig A3b–d), indicating that $t_{rearr}$ is primarily dictated by the instantaneous strength and range of the critical Casimir force. Notably, as shown in Fig. 3d, $a^2/D$ continues to increase even after the rapid quench is completed. This suggests that the local dynamics are not solely governed by the instantaneous CCF, but are also progressively hindered by the evolving crowded configuration and kinetic arrest.

We propose that this pathway selection is plausibly influenced by the ratio of $t_{quench}$ to these intrinsic relaxation timescales. At a slow quench rate (0.1℃/min), $t_{quench}$ is significantly longer than $t_{rearr}$, potentially providing sufficient time for the system to traverse a dense liquid intermediate and rearrange into ordered crystallites. As the quench rate increases to 1.5℃/min, $t_{quench}$ becomes comparable to or shorter than $t_{rearr}$. The rapid strengthening of both the magnitude and the range of the critical Casimir attraction kinetically traps the particles before they can rearrange. This dynamic arrest leads to nearly simultaneous aggregation and crystallization, resulting in the direct formation of small, frozen crystallites.

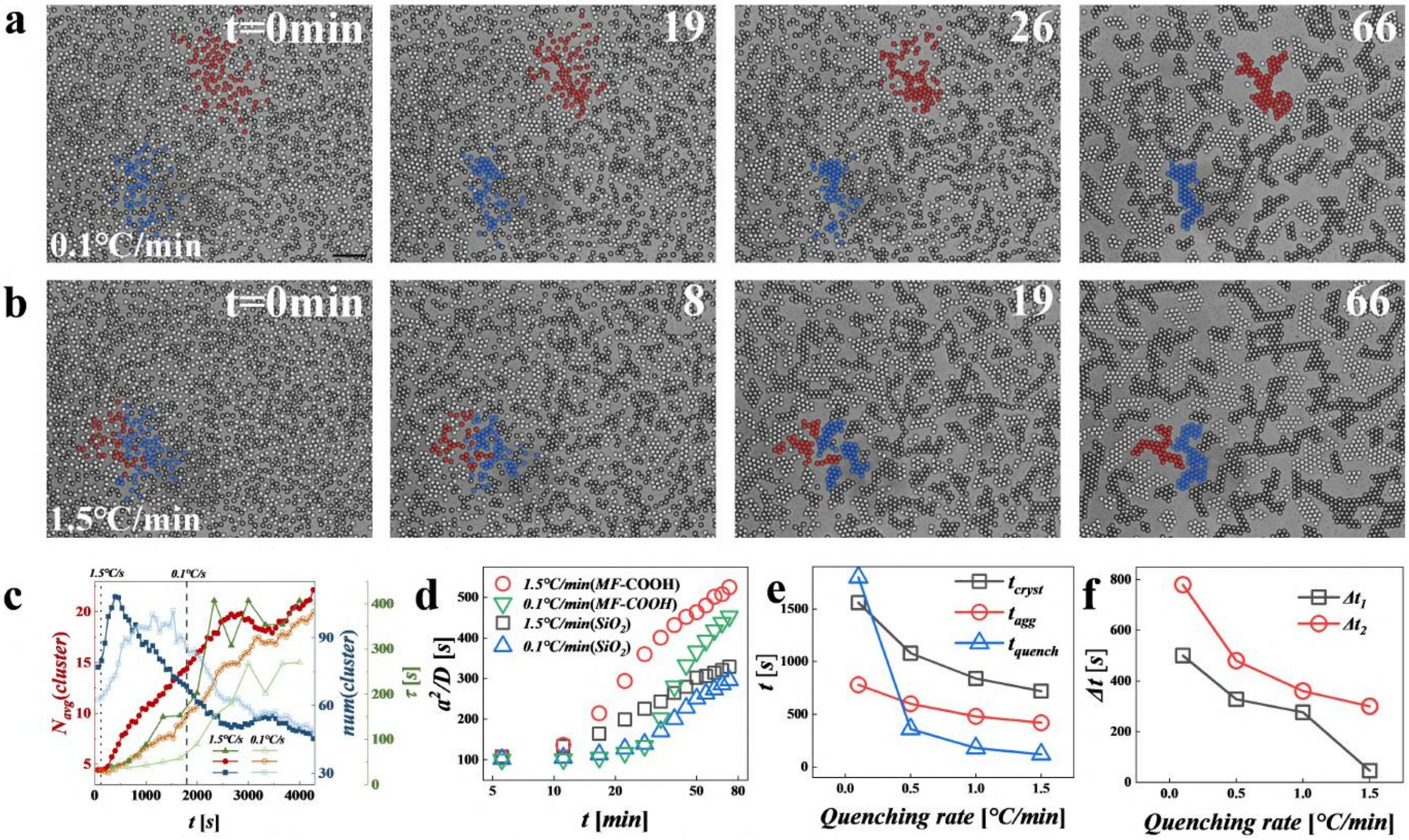

**FIG. 3.** Aggregation kinetics and characteristic timescales under different quenching rates. (a,b) Raw images with colored particles at different times for different quench rates: 0.1 °C/min (a) and 1.5 °C/min (b), from $\Delta T = 5$ K to 2 K, for $n_{SiO2}:n_{MF\text{-}COOH} = 1:1$ with area fraction 0.45. Blue particles track the formation of a $SiO_2$ cluster; red particles track the formation of an MF-COOH cluster. At 0.1 °C/min, particles first aggregate into high-density liquid clusters, which then crystallize from the interior outward. At 1.5 °C/min, particles form small crystallites locally before merging into larger crystallites. (c) Average cluster size $N_{avg}$(cluster), cluster number num(cluster), and relaxation time $\tau$ as functions of time for $SiO_2$ particles at 0.1 °C/min (open symbols) and 1.5 °C/min (filled symbols). Vertical dotted and dashed lines mark the times at which the target temperature is reached. (d) Brownian diffusion time $a^2/D$ as a function of time for different quench rates and-particle species. To calculate the non-equilibrium diffusion time, we extracted quasi-equilibrium data from every 1000-frame video segment to compute the mean square displacement (MSD) and the diffusion coefficient D, and then derived $a^2/D$, where a is the particle radius. (e) Characteristic timescales: aggregation time $t_{agg}$, crystallization time $t_{cryst}$, and quenching time $t_{quench}$ as functions of quenching rate. The aggregation and crystallization times are defined as the times corresponding to the first peaks in the derivative curves of the high-density fraction and of the crystalline fraction, respectively (as shown in Fig A3f). (f) Time differences $\Delta t_1$ and $\Delta t_2$ as functions of quench rate. $\Delta t_1$ is the difference in times at which $SiO_2$ and MF-COOH reach $A_{agg} = 0.5$ (as shown in Fig A3e), and $\Delta t_2$ is defined as $t_{cryst} - t_{agg}$. Both time differences decrease with increasing quench rate.

Finally, we examine the temporal coupling between species and between transition stages. Fig. 3f shows the evolution of $\Delta t_1$ and $\Delta t_2$ as functions of quenching rate. Here, $\Delta t_1$ is defined as the difference in times at which $SiO_2$ and MF-COOH reach the half-aggregation threshold $SiO_2$, detailed in (Fig. S3e); $SiO_2$ consistently reaches this threshold first, confirming that silica leads. $\Delta t_2$ is defined as the delay between densification and crystallization, $\Delta t_2 = t_{cryst} - t_{agg}$. As the quenching rate increases, both $\Delta t_1$ and $\Delta t_2$ decrease sharply. This indicates that rapid quenching compresses both the temporal separation between the aggregation of the two species due to deeper supersaturation[26,45] and the two-step sequence within each species, making the transitions appear nearly simultaneous (one-step-like crystallization).

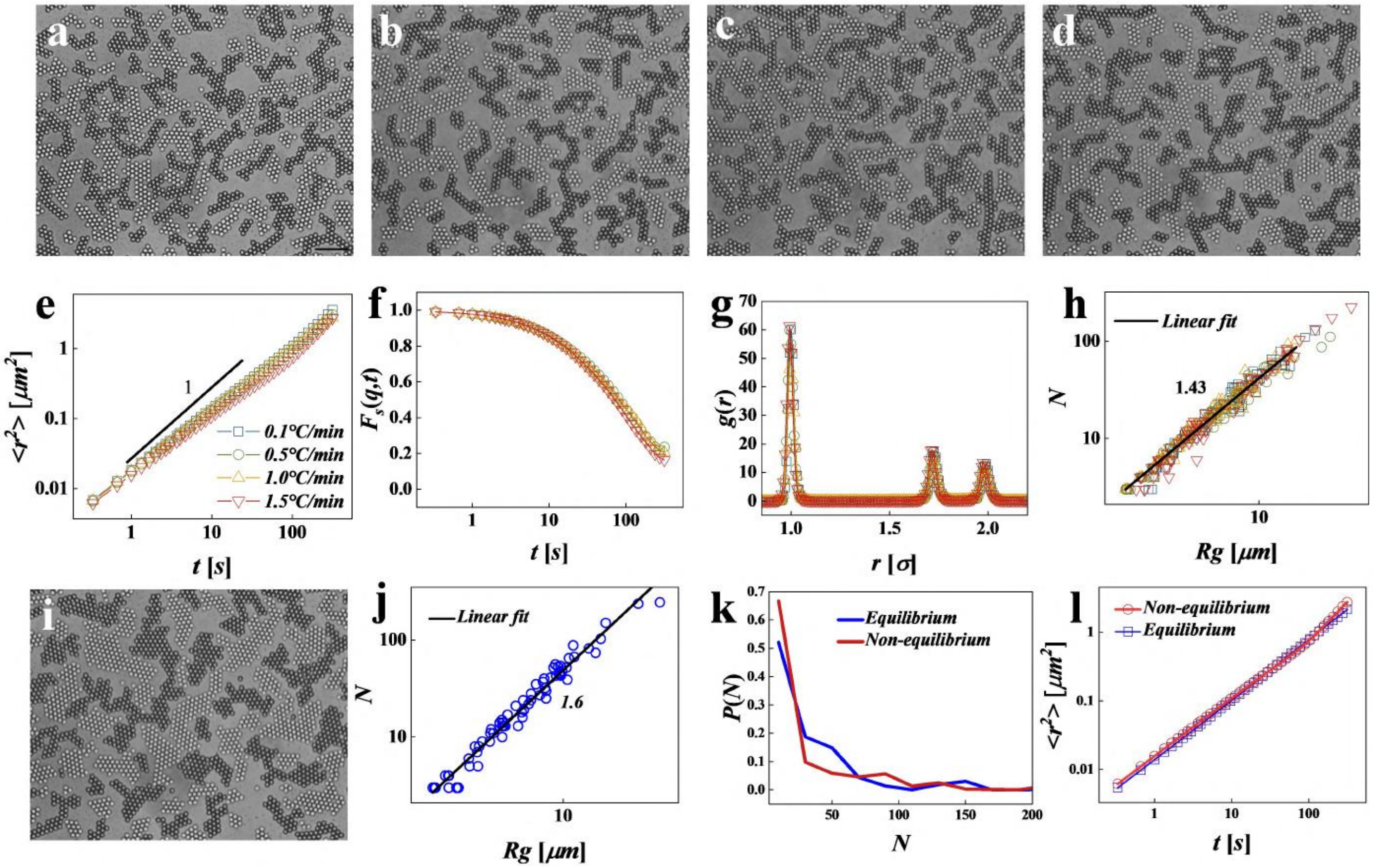

**FIG. 4.** Conditional convergence of final states under different thermal histories. (a–d) Raw images after reaching $\Delta T = 2$ K for $n_{SiO2}$:$n_{MF-COOH}$ = 1:1 with area fraction 0.45 and waiting for 40 min at quench rates of 0.1, 0.5, 1.0, and 1.5 °C/min, respectively. Structural and dynamical quantities were quantified over 40–45 min. The data nearly overlap across all quench rates, indicating that despite different kinetic pathways, the final state is the same—demixed, crystallized, and bijel-like—demonstrating that the final states converge to a common kinetically arrested metastable configuration rather than a thermodynamically equilibrated state. (e) Mean square displacement. (f) Intermediate scattering function. (g) Radial distribution function. (h) Radius of gyration versus cluster particle number; the solid line is a linear fit with slope 1.43, corresponding to a fractal dimension of 1.43. (i) Raw image of the final state obtained by stepwise equilibrium heating (holding at each intermediate temperature for at least 2 h), showing denser and more rounded clusters compared with the directly heated samples in (a–d). (j) Radius of gyration versus cluster particle number for stepwise-heated (open squares); the solid line is a linear fit with slope 1.6, corresponding to a higher fractal dimension and a more compact morphology. (k) Probability distribution of cluster particle number for the two thermal histories; the stepwise-heated sample shows a higher possibility at larger cluster sizes. (l) Mean square displacement for the two thermal histories; the two final states nearly coincides. Scale bar: 20 μm.

## D. Conditional Convergence of Final States and Ultraslow Coarsening

Despite the distinct non-equilibrium pathways followed at different quenching rates, the final states converge when the system has equilibrated at the target temperature. Fig. 4a–d shows raw bright-field images recorded after reaching $\Delta T = 2$ K and waiting for 40 min at quenching rates of 0.1, 0.5, 1.0, and 1.5 °C/min, respectively. All four images display the same characteristic morphology: a demixed, crystallized, and bijel-like structure in which pure-component domains of $SiO_2$ and MF-COOH coexist with no discernible dependence on the preceding kinetic pathway. This visual similarity strongly suggests that the quenching rate selects only the route by which the system arrives at the final state, not the state itself.

Ensemble-averaged quantities confirm this real-space observation, showing the final phase does not change statistically with quenching rate. Quantified over 40–45 min at $\Delta T = 2$ K, curves nearly overlap across all four rates. Fig. 4e shows mean square displacement (MSD) (Eq. (3)), with identical subdiffusive behavior. Fig. 4f shows the intermediate scattering function $F_s(q,t)$ (Eq. (8)), decaying identically and confirming pathway-independent relaxation at the final quasi-equilibrium state. Fig. 4g shows radial distribution function $g(r)$, with coincident peaks indicating identical local crystalline order. Fig. 4h shows radius of gyration versus cluster particle number, yielding a slope of 1.43 (fractal dimension 1.43) for all rates. These results establish that the final state—demixed, crystallized, and bijel-like—is a kinetically converged metastable state rather than a true thermodynamic equilibrium state, with different quench rates selecting pathways that converge to the same configuration.

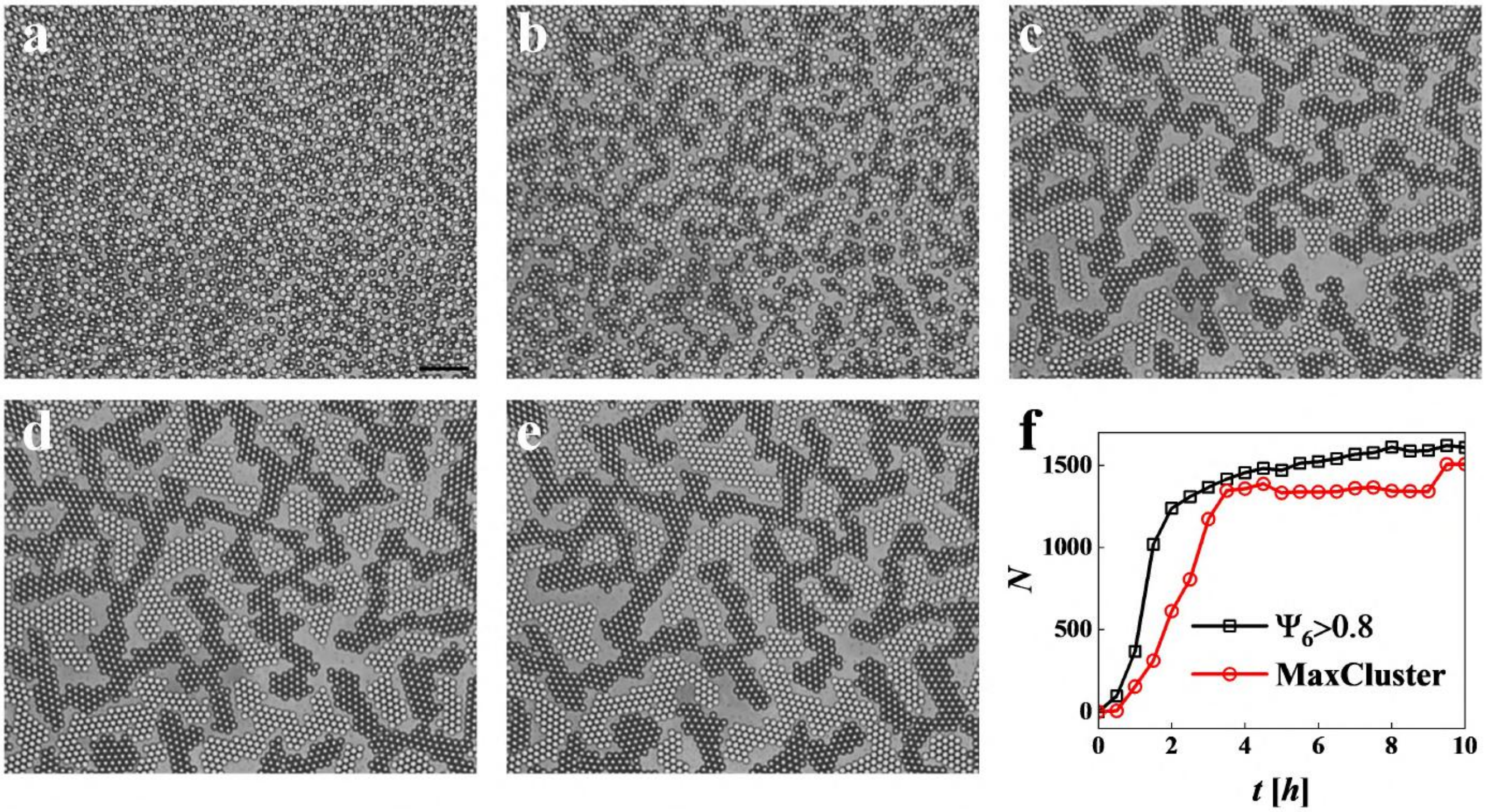

**FIG. 5.** Ultraslow structural relaxation. (a–e) Microscopy images at t = 0, 1, 3, 5, and 10 h after a 1.5 °C/min heating ramp from ΔT = 7 K to 2 K and subsequent holding at ΔT = 2 K, for $n_{SiO2}$:$n_{MF-COOH}$ = 1:1.33 with area fraction 0.60. (f) Number of particles with $\psi_6 > 0.8$ and maximum cluster size $N_{maxcluster}$ as functions of time; $N_{maxcluster}$ saturates while the number of particles with $\psi_6 > 0.8$ still increases slowly, showing slow but continuous coarsening over 10 hours. Scale bar: 20 μm.

The convergence observed above, however, holds only when the system is quenched to the same final temperature from the same initial state via the same protocol type but at different quenching rates. When thermal history differs qualitatively—stepwise equilibrium heating versus direct quenching—final states diverge. Fig. 4i shows a stepwise-heated sample (held at each intermediate temperature for at least 2 h), which exhibits markedly denser, more rounded clusters than directly heated samples (Fig. 4a–d). Quantitative analysis of the radius of gyration versus cluster particle number yields a steeper slope (Fig. 4j), corresponding to higher fractal dimension and more compact, space-filling morphology. This is further confirmed by cluster-size probability distributions: stepwise heating gives a higher possibility at larger sizes (Fig. 4k), whereas direct quenching gives broader distributions with a tail extending to larger, elongated clusters (Fig. 4k).

Remarkably, the MSD of the two final states nearly coincides (Fig. 4l), revealing a decoupling between local dynamics and mesoscopic structure. MSD probes the local cage effect46—how far a particle moves within its neighbor cage. The local packing density within clusters is similar in both histories, so MSDs are nearly identical, whereas fractal dimension and cluster-size distribution probe mesoscopic organization. Structural differences reside at larger length scales: stepwise heating allows relaxation at each intermediate attraction strength, enabling compact shapes that minimize interfacial energy; direct quenching subjects the system to a deep quench, kinetically arresting it in open, fractal configurations. This refines “final-state convergence”: it holds only for protocols sharing the same thermal history, and the state at $\Delta T = 2$ K is a deeply metastable configuration within the two-phase region, rather than a true thermodynamic equilibrium state.

Although ensemble-averaged quantities indicate the phase no longer changes statistically, the microscopic structure continues to evolve on much longer time scales, up to 10 hours. Fig. 5a–e presents microscopy images at $t$ = 0, 1, 3, 5, and 10 h after a 1.5 ℃/min heating ramp from $\Delta T = 7$ K to 2 K and subsequent holding at $\Delta T = 2$ K. Over this interval, small clusters slowly coalesce and the characteristic domain size gradually increases, while the overall demixed and crystallized morphology is preserved. This ultraslow coarsening proceeds without any change in the underlying phase behavior: although the system is very close to equilibrium and the phase does not change, its microstructure continues to evolve toward larger length scales with extremely sluggish kinetics. This indicates a deep two-phase region[47] rather than near-critical conditions[48]. Fig. 5f quantifies this slow evolution, plotting the number of particles with $|\psi_6| > 0.8$ and the maximum cluster size $N_{MaxCluster}$ over time. Over 10 hours, $N_{MaxCluster}$ saturates while the number of ordered particles continues to increase slowly, the saturation of the maximum cluster size alongside the continuous increase of ordered particles indicates slow structural relaxation (aging). Particles slowly rearrange along the corrugated surfaces of existing aggregates, indicating coarsening proceeds by gradual incorporation of particles into existing crystalline domains by overcoming high local energy barriers imposed via the shortranged crit-ical Casimir forces. Such glassy, ultraslow aging is a hallmark of a system quenched deep into a two-phase region, the system is still approaching equilibrium on time scales far beyond the experimental window.

The final structure is a bijel-like composite in which a rigid, fractal $SiO_2$ network forms the skeleton and MF-COOH clusters are locked within the remaining voids (Fig. 5e). Its formation is kinetically controlled by the asynchrony of the two species: $SiO_2$, with stronger self-attraction, aggregates and crystallizes first while MF-COOH remains liquid, so that the interface between the growing $SiO_2$ network and the surrounding MF-rich phase is soft and deformable, allowing the fractal $SiO_2$ network to occupy the available space before MF-COOH can organize. By the time MF-COOH crystallizes, the $SiO_2$ network has already formed rigid crystalline clusters, leaving limit space for MF-COOH to percolate and forcing it to crystallize within confined space. The result is a spatially constrained, highly non-spherical network inherited from the liquid–liquid phase separation stage[44], in which mutual confinement during demixing and early crystallization lock in an elongated structure that MF-COOH must accommodate.

## E. Phase Behaviors across Different Area Fractions

To assess how crowding influences chemically selective demixing, we vary the total particle area fraction. Fig. 6 summarizes the phase behavior over area fractions $\Phi = 0.12$, 0.36, 0.45, and 0.74 versus $\Delta T$ for the particle number ratio $n_{\mathrm{SiO2}}:n_{\mathrm{MF-COOH}}$ is around 1:1. The left vertical axis denotes area fraction $\Phi$, the right vertical axis denotes $n_{\mathrm{SiO2}}:n_{\mathrm{MF-COOH}}$, and the horizontal axis $\Delta T$. Representative bright-field images are shown for each area fraction at selected temperatures. As $\Phi$ increases, the temperature at which aggregation and component separation occur shifts systematically closer to $T_c$ (smaller $\Delta T$). At $\Phi = 0.12$, the two species remain essentially mixed until $\Delta T = 2$ K, where pronounced aggregation and demixing finally emerge. At $\Phi = 0.36$, $SiO_2$ particles already exhibit pronounced aggregation at $\Delta T = 3$ K, and demixing occurs over a broader temperature window. At $\Phi = 0.74$, reduced interparticle spacing constrains particle motion toward kinetic freezing, and no large-scale phase separation occurs even at $\Delta T = 2$ K. Thus, area fraction provides an additional control parameter. A particularly noteworthy feature emerges at the highest area fraction ($\Phi = 0.74$), where the system forms a crystalline assembly rather than demixing into pure-component domains. At this concentration, crystalline order is already present at $\Delta T = 6$ K and persists at $\Delta T = 2$ K, indicating that the dense packing stabilizes a solidlike structure that is resistant to large-scale phase separation.

# III. SUMMARY AND DISCUSSION

We investigated demixing and crystallization in a quasitwo-dimensional binary colloidal system of equal-sized $SiO_2$ and MF-COOH spheres in a critical water–$C_{12}E_5$ solution. CCF in this solvent drive chemically selective demixing and stepwise crystallization. Following demixing, both species crystallize via a two-step pathway: dense liquid clusters form first and then crystallize. This persists across composition ratios. The pathway depends strongly on quenching rate: slow quenching yields liquid-like clusters that crystallize and coalesce; rapid quenching yields small crystallites that merge directly. Final states converge for direct quenching to the same temperature, but stepwise equilibration versus direct quenching yields distinct metastable states, indicating a deep two-phase region[47] with ultraslow structural relaxation over >10 h. The final structure is governed by area fraction, transitioning from isolated pure-component crystallites at low area fractions to bijel-like structures at intermediate area fractions and to a mixed colloidal alloy at high area fractions. This high-density structure is a kinetically arrested co-crystal (or glassy alloy) rather than a thermodynamic equilibrium phase, dictated by geometric constraints. While the underlying phase transitions and kinetic pathways share generic features with monodisperse attractive colloids[30,31,33], the precise coupling of demixing and crystallization observed here is uniquely driven by the binary asymmetric surface chemistry and the wide tunable window of CCF. These results establish a new route to species-specific CCFs and pathway-dependent crystallization in multicomponent colloids.

The chemically selective demixing most plausibly originates from asymmetric boundary conditions in water–$C_{12}E_5$, where interfacial preference is governed by $C_{12}E_5$ adsorption rather than hydrophilic/hydrophobic contrast. $C_{12}E_5$ binds strongly to silica via hydrogen bonding between ethylene oxide units and surface silanols[49–51], whereas its uptake on MF-COOH may differ; because $C_{12}E_5$ also adsorbs on semipolar PMMA and weakly on mica[52,53], adsorption cannot be inferred from hydrophilicity alone. Indeed, while recent binary CCF systems have achieved particle-specific interactions by different degrees of hydrophilicity and purely attractive interactions[11], the nominally similar hydrophilicity of our particles implies a subtler mechanism driven by surface chemistry. We therefore treat as plausible, not established, that $SiO_2$ acquires a $C_{12}E_5$-rich layer while MF-COOH remains relatively water-rich or adsorbs $C_{12}E_5$ much more weakly. The two species would then adopt opposite adsorption preferences, favoring $SiO_2$–$SiO_2$ and MF-COOH–MF-COOH attraction but penalizing $SiO_2$–MF-COOH contacts, consistent with like-attracts/unlike-repels (or weaker attracts) demixing, earlier silica aggregation, and avoidance of unlike pairs. Extending this approach to a larger adsorption contrast should further separate the aggregation temperatures of the two species, potentially driving the system into qualitatively different phase behavior. Because $C_{12}E_5$ adsorption near the cloud point is temperature-sensitive[49], this boundary condition may itself evolve with $\Delta T$. Surface chemistry can thus program surfactant adsorption to tune the strength and sign of critical Casimir interactions without strongly contrasting wettabilities. Further experiments about direct adsorption[52] and force[36] measurements, together with density-field simulations[54], are needed to map adsorption density onto interaction strength and sign.

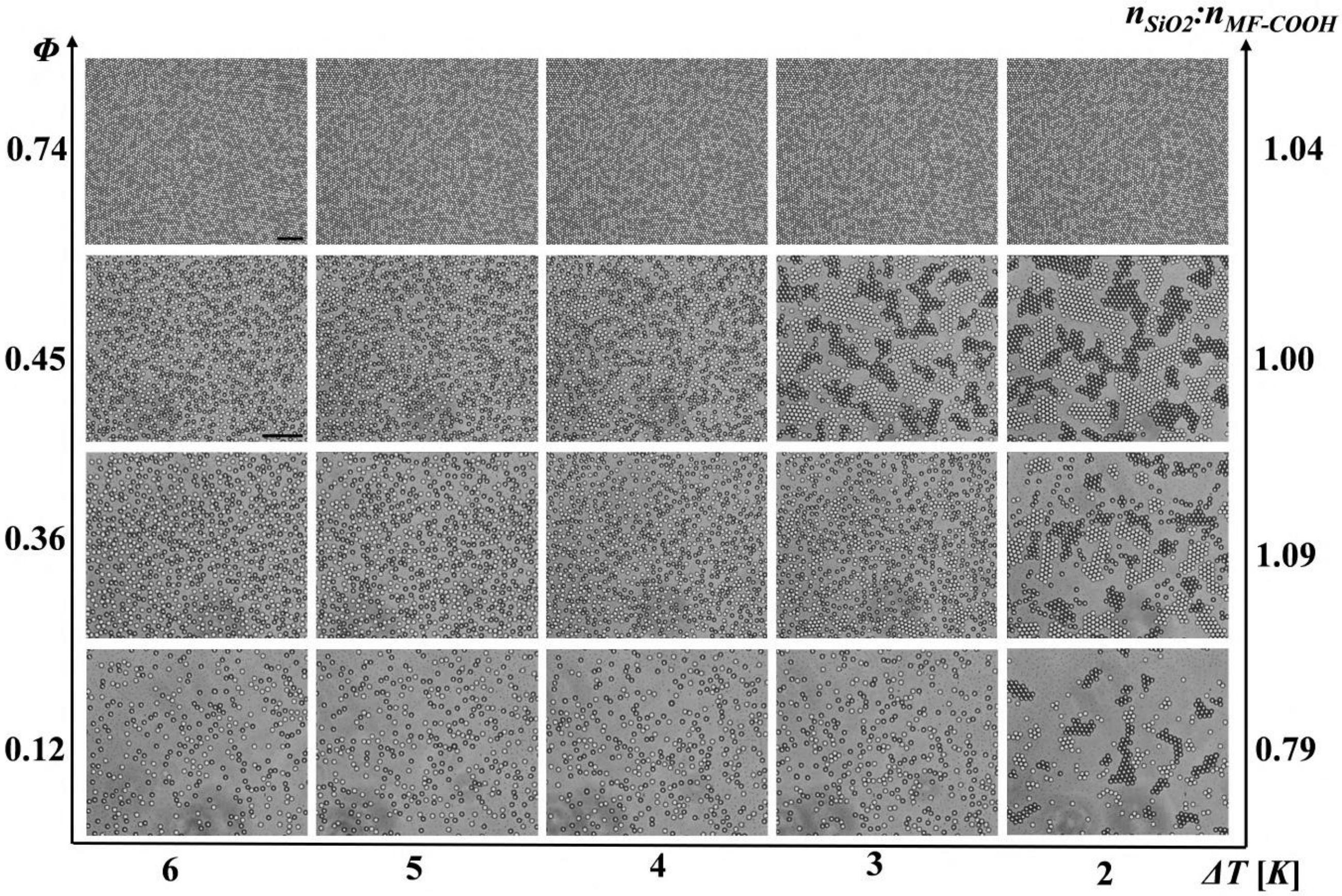

**FIG. 6.** Microscopy images of the system at different area fractions as a function of temperature. White spheres are $SiO_2$, and spheres with dark rims are MF-COOH. The left vertical axis represents the system area fraction, the right vertical axis represents the $SiO_2$/MF-COOH particle number ratio, and the horizontal axis represents the temperature offset $\Delta T$. As the area fraction increases, the temperature at which particle aggregation and component separation occur gradually decreases. At an area fraction of 0.12, the two types of particles show pronounced aggregation and component separation only when $\Delta T = 2$ K. When the area fraction increases to 0.36, $SiO_2$ particles already show pronounced aggregation at $\Delta T = 3$ K. Upon further increasing the area fraction to 0.74, the average interparticle spacing is significantly reduced, particle motion becomes constrained and tends toward kinetic freezing; even when the temperature is lowered to $\Delta T = 2$ K, no pronounced phase separation occurs. Scale bars: 20 μm.

The kinetic pathways are consistent with nonclassical, dense-liquid-mediated crystallization[8]; high-density liquidlike regions emerge before significant crystalline order. It is important to acknowledge that this two-step pathway, as well as its dependence on quench rate, are generic features also observed in monodisperse attractive colloids[32,33]. However, in our binary system, the continuous tunability of CCF couples this kinetic pathway with the asynchronous crystallization of the two species. Because $SiO_2$ solidifies earlier, it kinetically arrests its own dense-liquid intermediate, altering the free volume and relaxation space available for MF-COOH. Thus, the generic freeze-rearrange competition[26,27] is spatially and temporally partitioned between the two species, yielding unique hierarchical structures absent in single-component systems.

Furthermore, the morphological divergence between rapid quenching (open, fractal, $D_f = 1.43$) and stepwise heating (compact, space-filling, $D_f = 1.6$) could additionally be influenced by hydrodynamic interactions (HI). As demonstrated by Tanaka and Araki[55], HI can partly affect aggregation morphology by hindering face-to-face collisions, but only at short-time scale. Under rapid quenching, the sudden strengthening of CCF kinetically freezes the particles before long-range structural relaxation can occur, potentially preserving HIinfluenced open configurations. Conversely, stepwise heating provides a controlled relaxation protocol at each intermediate attraction strength; the weaker CCF grants particles sufficient time to overcome viscous HI resistance, minimizing interfacial energy to form compact morphologies. Consequently, qualitatively different thermal histories trap distinct metastable states (Fig. 4i–l), even though their local cage dynamics (MSD) nearly coincide. This decoupling indicates that local caging is dictated by short-range CCF, whereas the mesoscopic architecture may be influenced by long-range HI and thermal history. More importantly, extended observation over 10 hours (Fig. 5) reveals that even the directly quenched state is not permanently frozen. Particles continuously incorporate into existing crystalline domains, indicating an ultraslow structural relaxation (aging). This gradual local rearrangement toward a more compact state confirms that the system remains deeply metastable, and sufficient thermodynamic relaxation time can ultimately override the HI-induced open structures.

The final macroscopic structure is governed by the initial area fraction. At intermediate area fractions, asynchronous crystallization yields bijel-like structures: under mutual confinement during liquid–liquid phase separation, $SiO_2$ first locks into an elongated spinodal network[44] and forms a rigid skeleton, forcing MF-COOH to crystallize in the remaining space—akin to sequential precipitation in binary alloys[11]. At low area fractions, neither species forms a space-spanning network. In contrast, at high area fractions ($>0.70$), geometric constraints suppress large-scale rearrangements, locking the species into a mixed colloidal alloy. While the equilibrium assembly by Kodger et al. typically results in either a heterostructure of interpenetrating A-rich and B-rich crystalline domains or a thermodynamically stable solid solution (driven by slow annealing)[11], our dense system is kinetically arrested into a homogenously mixed co-crystal rather than a thermodynamic equilibrium state[9]. This concentration-controlled transition between demixed bijel-like composites and kinetically arrested alloys offers a route to design multicomponent materials with tailored morphologies.

These observations highlight fundamental distinctions between our work and recent equilibrium assemblies of binary CCF systems[11]. First, while Kodger et al. utilized a ~ 7% size difference and purely attractive interactions of varying strengths to induce fractionation, our system employs strictly equal-sized particles where size-induced strain is eliminated, isolating surface chemistry as the sole variable. Second, their system achieves sequential crystallization via a hierarchy of purely attractive interactions ($UAA > UAB > UBB$). In contrast, our observations are consistent with a system exhibiting a much stronger asymmetry, which we interpret as $UAA > UBB > UAB$. Although direct pair potentials were not measured, this proposed hierarchy provides a consistent interpretation of the observed strong cross-repulsion and nearly complete spatial demixing. Because the cross-interaction $UAB$ is the weakest (manifesting as an effective repulsion (or significantly weaker attraction)), it dramatically suppresses heterotypic mixing, driving a more complete and thorough spatial demixing of our observations are consistent with a system exhibiting a much stronger asymmetry. Third, their study primarily focuses on equilibrium phase behavior and near-equilibrium melting and annealing processes. In contrast, our work extends into the deeply non-equilibrium pathways, resolving the kinetics of two-step crystallization and long-term structural ageing.

Looking forward, extending this approach beyond two species—for example, by utilizing multiple particle types distinguished by different surface functional groups (such as $-NH_2$, -OH) or varying densities of -COOH —could further increase the complexity of the phase behavior. Another promising route is to impose a continuous or stepped gradient of functional groups on anisotropic particles (e.g., rods, ellipsoids, or platelets). Such gradients can be imposed between distinct faces, coupling chemical patterning to shapeinduced orientational ordering and providing an independent handle on the strength and directionality of CCF[56]. Whether such kinetic competition and structural aging govern three-dimensional systems, oscillatory protocols, or mixtures with competing attractions remains an open question. Further experiments and simulations, particularly on long-term stability and the response to external fields or mechanical deformation, would help establish the generality of this behavior across binary, higher-order, and patchy or gradient-functionalized mixtures. Such studies could also clarify whether similar phase behavior and kinetic pathways exist in other multicomponent soft materials, including polymer blends and nanoparticle–polymer composites, thereby linking colloidal model experiments to practical materials design.

## IV. METHODS

### A. Materials and Sample Preparation

$C_{12}E_5$ solutions were prepared in deionized water and stored at 20 ℃. $SiO_2$ particles (diameter 2.83 $\mu$m, 5% w/v aqueous suspension) and melamine resin MF-COOH particles (diameter 2.84 $\mu$m, 10% w/v aqueous suspension) were purchased from Microparticles GmbH and used as received. Equal diameters eliminate size effects, leaving surface chemistry as the sole differentiating factor. Binary mixtures at $n_{\text{SiO2}}:n_{\text{MF-COOH}}$ ratios of 1:1, 1:2, and 2:1 were prepared by mixing appropriate volumes of the two stock suspensions. Each mixture was centrifuged (6000 rpm, 2 min), the supernatant removed, and the particles redispersed in a 1.2 wt% aqueous $C_{12}E_5$ solution; this cycle was repeated three times to fully replace the original medium. The suspension (10 $\mu$L) was injected into a rectangular glass capillary (inner height 100 $\mu$m, length 25000 $\mu$m, width 2300 $\mu$m) and sealed with epoxy.

### B. Temperature Control and Optical Microscopy

The sealed capillary was mounted on an inverted bright-field microscope equipped with a CCD camera. Because the particles are denser than the medium, they sediment into a quasi-two-dimensional layer near the bottom substrate, enabling single-particle imaging. Temperature was controlled by an objective heater (Okolab) mounted on a 60× oil-immersion objective, with an accuracy of approximately 0.001 ℃; heating rates between 0.1 and 1.5 ℃/min were programmed. After mounting, samples were equilibrated at 20 ℃ for 2 h. For equilibrium measurements, the sample was heated stepwise from 24 to 31 ℃ in 0.5 or 1 ℃ increments and held at each target temperature for at least 1 h before recording. For non-equilibrium measurements, the sample was heated directly to 30 ℃ at controlled rates, and video recording began immediately upon heating and continued for at least 1 h after the target temperature was reached.

## C. Image Analysis and Data Processing

**Particle identification and tracking.** Particle coordinates were extracted from bright-field videos by thresholding, holefilling, and connected-component analysis; regions with abnormal areas were discarded, and the centroid of each connected region was taken as the particle position. Although MF-COOH and $SiO_2$ particles have nearly identical physical diameters, they were distinguished by their apparent size—MF-COOH particles exhibit a pronounced dark rim due to their different refractive index, giving a smaller effective connected area after thresholding. Trajectories were obtained using a position-continuity-based tracking algorithm that matches particle positions across adjacent frames with a maximum-displacement constraint[43].

**Radial distribution functions $g(r)$.** For each frame, we computed the like-pair radial distribution functions $g_{\mathrm{AA}}(r)$ and $g_{\mathrm{BB}}(r)$, and the cross-pair radial distribution function $g_{\mathrm{AB}}(r)$, where $A$ and $B$ denote $SiO_2$ and MF-COOH, respectively. For like pairs, $g_{\mathrm{AA}}(r)$ is defined as

$$g_{\mathrm{AA}}(r) = \frac{N_{\mathrm{AA}}(r)}{N_A \rho_A 2\pi r \Delta r}, \tag{1}$$

where $N_{\mathrm{AA}}(r)$ is the total number of $A$ particles within an annular region of radius $r$ to $r + \Delta r$ around a central $A$ particle, $NA$ is the total number of $A$ particles, and $\rho_A$ is the two-dimensional number density of $A$ particles. The cross-pair function is defined analogously:

$$g_{\mathrm{AB}}(r) = \frac{N_{\mathrm{AB}}(r)}{N_A \rho_B 2\pi r \Delta r}, \tag{2}$$

where $N_{\mathrm{AB}}(r)$ is the number of $B$ particles within the annular region around a central $A$ particle, and $\rho_B$ is the number density of $B$ particles. All three functions are normalized with respect to an ideal uniform distribution: $g(r) = 1$ indicates random distribution, $g(r) > 1$ indicates enhanced spatial correlation, and $g(r) < 1$ indicates reduced probability relative to random, reflecting spatial repulsion or separation.

**Cluster analysis and mean square displacement.** Clusters were identified using a nearest-neighbor distance threshold of 1.2 particle diameters. For each cluster, the number of constituent particles and the radius of gyration were computed.

The mean square displacement (MSD) of individual particles was calculated as

$$\mathrm{MSD}(t) = \langle |\boldsymbol{r}_i(t_0 + t) - \boldsymbol{r}_i(t_0)|^2 \rangle, \tag{3}$$

where $t_0$ is the reference (initial) time and $t$ the lag time.

**Local area fraction fluctuation.** The local area fraction $\rho_i$ is defined as the ratio of the projected area of particle $i$ to its Voronoi cell area:

$$\rho_i = \frac{A_{\mathrm{particle}}}{A_{\mathrm{Voronoi}}^{(i)}} = \frac{\pi\sigma^2/4}{A_{\mathrm{Voronoi}}^{(i)}}, \tag{4}$$

where $\sigma$ is the particle diameter and $A^{(i)}_{\mathrm{Voronoi}}$ is the Voronoi cell area of particle $i$. The value of $\rho_i$ ranges from 0 to 1: $\rho_i \rightarrow 1$ indicates that the particle is closely surrounded by neighboring particles, while a smaller $\rho_i$ indicates looser local packing.

Its fluctuation (susceptibility) is defined as

$$\chi_\rho = \frac{1}{N} \sum_{j=1}^{N} \left( {\rho_j}^2 - \langle \rho_i \rangle^2 \right), \tag{5}$$

where $N$ is the total number of particles, $\rho_i$ is the local area fraction. $\chi_\rho$ exhibits a peak near the phase separation temperature, reflecting the maximization of local density fluctuations.

**Sixfold bond-orientational order parameter fluctuation.** The sixfold bond-orientational order parameter of particle $i$ is defined as

$$\psi_6(i) = \frac{1}{N_i} \sum_{j=1}^{N_i} e^{\mathrm{i}6\theta_{\mathrm{ij}}}, \tag{6}$$

where $N_i$ is the number of nearest neighbors of particle $i$, and $\theta_{ij}$ is the angle between the bond connecting particles $i$ and $j$ and a reference axis. Taking the modulus $|\psi_6(i)|$, a value close to 1 indicates local hexagonal order, while a value close to 0 indicates disorder.

Its fluctuation (susceptibility) is defined as

$$\chi_6 = \frac{1}{N} \sum_{j=1}^{N} \left( |\psi_6|^2 - \langle |\psi_6| \rangle^2 \right), \tag{7}$$

where $N$ is the total number of particles. $\chi_6$ exhibits a peak near the crystallization transition temperature, marking the onset of local hexagonal ordering.

**Intermediate scattering function.** The intermediate scattering function describes the time correlation of single-particle motion at wavevector $\boldsymbol{q}$:

$$F_{\mathrm{s}}(q,t) = \frac{1}{N}\left\langle \sum_{i=1}^{N} e^{\mathrm{i}q\cdot[\boldsymbol{r}_i(t)-\boldsymbol{r}_i(0)]} \right\rangle, \tag{8}$$

where $\boldsymbol{r_i(t)}$ is the two-dimensional position vector of particle $i$ at time $t$, $\boldsymbol{q}$ is the wavevector, and $q = |\boldsymbol{q}_{\mathbf{max}}|$. $\langle\cdot\rangle$ denotes the average over multiple starting times or ensembles.

## ACKNOWLEDGMENTS

Li Tian acknowledges the funding supported by the Wenzhou Municipal Bureau of Science and Technology under the Basic Public Welfare Research Project (Grant No. L2023003) and the Natural Science Foundation of Zhejiang Province under the Exploratory Youth Project (Grant No. LQ24A040006) and Wenzhou University (Startup Funding). Bo Li acknowledges the National Natural Science Foundation of China (Distinguished Young Scholars Funding, Overseas; Young Scientists Fund - Category C, Grant No. 32500692) and Wuhan University (Talents Startup Funding). DeepSeek v4 was used for text polishing under the supervision of the authors.

## DATA AVAILABILITY STATEMENT

The data that support our findings of this study are available from the corresponding author upon reasonable request.

## CONFLICTS OF INTEREST

The authors declare no competing interests.

## AUTHOR CONTRIBUTIONS

L.T. and B.L. conceived and supervised the research. L.T. designed and performed the early experiments. J.C. performed further experiments. J.C., L.T., and B.L. analyzed the data. C.B. provided critical insights into the physical interpretation, guided the timescale analysis, and contributed to the preparation and rigorous revision of the manuscript. All authors discussed the results. L.T., B.L., and C.B. prepared the paper.

## Appendix A: Generality of Chemically Selective Demixing across Composition Ratios

Fig. A1 examines the demixing behavior at composition ratios $n_{\mathrm{SiO2}}:n_{\mathrm{MF-COOH}}$ = 1:2 and 2:1. Bright-field images at selected temperature offsets (Fig. A1a–h) show that, regardless of the ratio, the mixture demixes into pure-component clusters as the temperature approaches the solvent critical point. The same qualitative trend is observed for all compositions: like-particle clusters form and grow, while heterotypic mixing is suppressed. Radial distribution functions (Fig. A1i,j) confirm that the first-peak heights of the like-pair functions increase as $\Delta T$ decreases, whereas the unlike-pair first peak decreases and falls below unity at $\Delta T \approx 3$ K. This demonstrates that like-particle attraction and unlike-particle repulsion (or weaker attraction) persist across all composition ratios. Furthermore, the aggregation intensity $A$ and the number of particles with $|\psi_6| > 0.8$ (Fig. A1k,l) show that $SiO_2$ consistently aggregates and crystallizes prior to MF-COOH, regardless of the ratio. The main quantitative difference is that the demixing onset shifts to lower temperature (larger $\Delta T$) as the composition deviates from 1:1, indicating that the balance between species tunes the effective interactions and packing constraints while preserving the underlying chemically selective mechanism.

## Appendix B: Definitions of $\Delta T_1$ and $\Delta T_2$

Fig. A2 defines the two temperature differences used to quantify the asynchrony between densification and crystallization, and between the crystallization onsets of the two species. For each species, the normalized survival fraction of crystalline particles is plotted as a function of $\Delta T$ (Fig. A2a). The crystallization point is defined as the temperature at which this fraction reaches unity. $\Delta T_1$ is then defined as the difference between the crystallization points of $SiO_2$ and MF-COOH: $\Delta T_1 = \Delta T\mathrm{cryst}(\mathrm{SiO_2}) - \Delta T\mathrm{cryst}(\mathrm{MF\text{-}COOH})$. A positive $\Delta T_1$ indicates that $SiO_2$ crystallizes at a larger $\Delta T$ (i.e., at a lower temperature) than MF-COOH, meaning $SiO_2$ leads. Similarly, Fig. A2b compares the normalized survival fraction of dense liquid clusters with that of crystalline particles for $SiO_2$. The clustering point is defined as the temperature at which the cluster survival fraction reaches unity, and $\Delta T_2$ is the temperature difference between the crystallization point and the clustering point. $\Delta T_2$ thus measures the temperature window over which the dense liquid state exists before crystallization, directly quantifying the separation between densification and crystallization. These definitions allow us to systematically compare the two-step pathway and the asynchrony between species across different composition ratios.

## Appendix C: Aggregation Kinetics, Quasi-Equilibrium Dynamics, and Characteristic Timescales

Fig. A3 provides a comprehensive analysis of the aggregation kinetics, equilibrium dynamics, and the rigorous definitions of characteristic timescales for both particle species. First, Fig. A3a shows the aggregation kinetics specifically for MF-COOH particles at two representative quench rates: 0.1 ℃/min (slow) and 1.5 ℃/min (rapid). The average cluster size, cluster number, and relaxation time are plotted as functions of time. At both rates, when the cluster number decreases, the average cluster size increases markedly, reflecting coalescence and coarsening. However, at 1.5 ℃/min, the cluster number is higher and the average cluster size increases more steeply than at 0.1 ℃/min, indicating that rapid quenching generates many small crystallites that merge quickly. Concurrently, the relaxation time grows faster at the higher quench rate, signaling more rapid dynamical arrest. These trends are qualitatively identical to those observed for $SiO_2$ in the main text, confirming that both species follow the same quench-rate-dependent pathway selection. To quantify the underlying equilibrium Brownian dynamics, Figs. A3b–d analyze the behavior of both $SiO_2$ and MF-COOH as a function of temperature offset $\Delta T$. Fig. A3b plots the mean square displacement (MSD) for equilibrium data at various $\Delta T$. As the system approaches the critical point (decreasing $\Delta T$), the slope of the MSD becomes smaller, indicating stronger dynamical arrest due to the enhanced critical Casimir attraction.

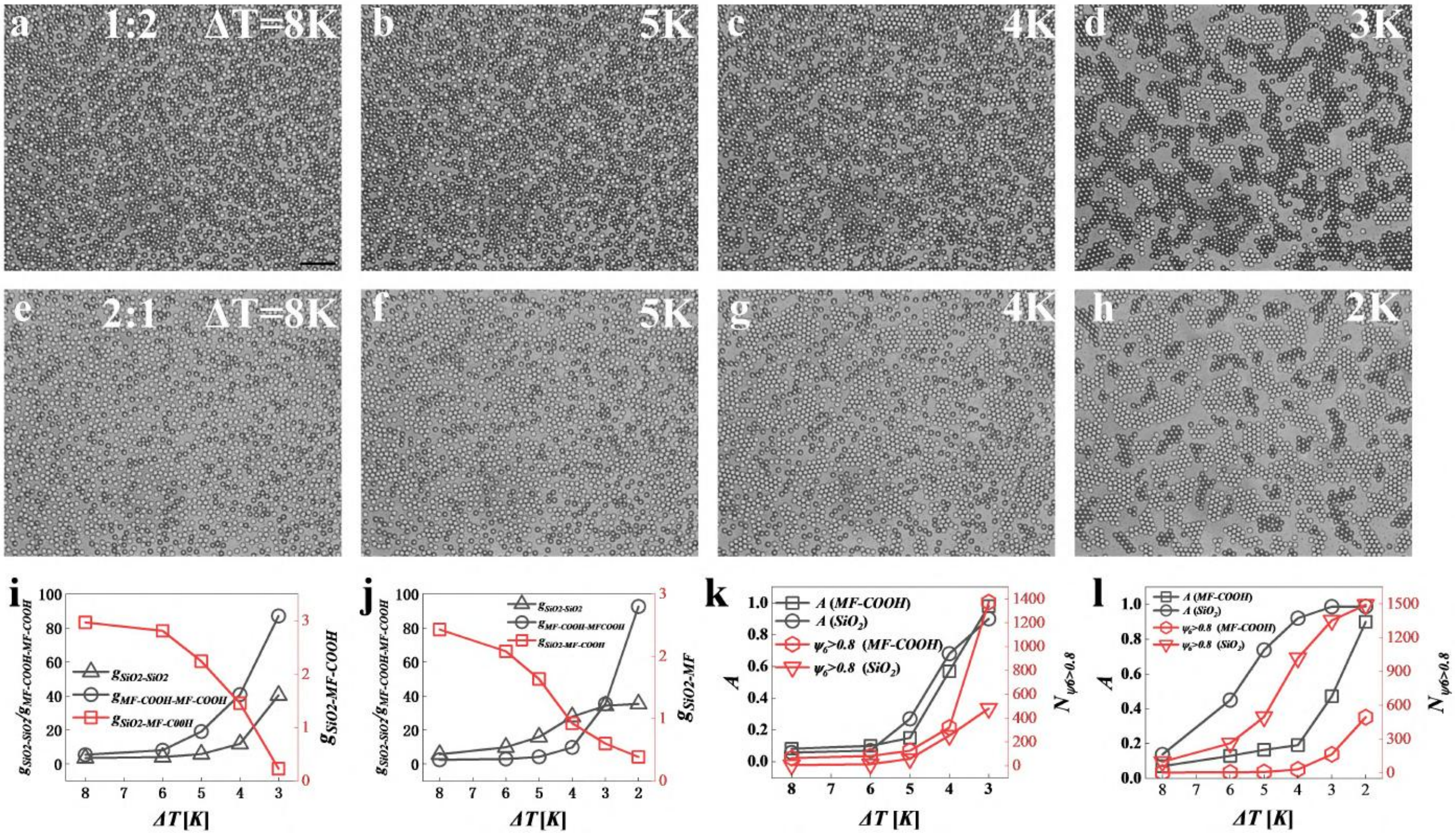

**FIG. A1.** Structure and phase separation characteristics of the $SiO_2$ and MF-COOH mixed colloidal system at different temperatures and composition ratios. (a–d) Bright-field microscopy images for $n_{SiO2}:n_{MF-COOH} = 1:2$ at $\Delta T = 8$, 5, 4, and 3 K, where white spheres are $SiO_2$ and dark-rimmed spheres are MF-COOH; as the temperature approaches the critical temperature, the mixed system demixes into pure-component clusters and crystallizes. (e–h) Bright-field microscopy images for $n_{SiO2}:n_{MF-COOH} = 2:1$ at $\Delta T = 8$, 5, 4, and 2 K; as the temperature approaches the critical temperature, the mixed system similarly demixes into pure-component clusters and crystallizes. (i,j) First-peak height of the radial distribution functions as a function of temperature for $n_{SiO2}:n_{MF-COOH} = 1:2$ and 2:1, respectively. The first-peak heights of the like-particle radial distribution functions increase as the temperature approaches the critical temperature, while the first peak of the unlike-particle radial distribution function decreases with temperature and even drops below 1 at $\Delta T = 3$ K, indicating that at different particle number ratios, like particles still attract and unlike particles repel (or attract more weakly). (k,l) Aggregation intensity A and the number of particles with local sixfold bond-orientational order parameter $|\psi_6| > 0.8$ as functions of temperature for $n_{SiO2}:n_{MF-COOH} = 1:2$ and 2:1, respectively, showing that at different particle number ratios, $SiO_2$ always aggregates prior to MF-COOH. Scale bars: 20 µm.

For short lag times $t$ in two dimensions, the MSD follows MSD = $4Dt$. From these MSD curves, we extract the diffusion coefficient $D$ (Fig. A3c), which decreases monotonically as $\Delta T \rightarrow 0$ for both species. Consequently, the Brownian diffusion time, defined as $a^2/D$ (where $a$ is the particle radius), increases significantly upon approaching $T_c$ (Fig. A3d). This temperature-dependent diffusion time sets a crucial physical baseline for the particle rearrangement timescale. Finally, Figs. A3e and A3f clarify the rigorous definitions of the characteristic timescales used in the main text for both species. Fig. A3e shows the aggregation intensities of $SiO_2$ and MF-COOH, where $\Delta t_1$ is defined as the temporal delay between them reaching the half-aggregation threshold ($A_{agg} = 0.5$). To characterize the two-step phase transition, Fig. A3f plots the number fractions of high-density ($\rho > 0.5$) and crystalline ($\psi_6 > 0.8$) particles alongside their time derivatives. We define the aggregation time $t_{agg}$ and crystallization time $t_{\mathrm{cryst}}$ as the times corresponding to the first peaks (the times of fastest structural change) in the derivative curves of the high-density fraction and of the crystalline fraction, respectively. Extracting these characteristic timescales allows us to quantitatively map the freeze–rearrange competition across different quench protocols.

## Appendix D: Supplementary Videos

**Supplemental Video 1.** SIVideo1.mp4 — Demixing and crystallization of the $n_{\mathrm{SiO2}}:n_{\mathrm{MF-COOH}} = 1:1$ mixture (area fraction 0.45) observed at the equilibrium states reached at $\Delta T = 7, 5, 4, 3.5, 3$, and 2 K. The sequence is recorded in bright field, and each frame is labeled with the corresponding value of $\Delta T$. Playback is sped up 20 times with respect to real time. White spheres are $SiO_2$ and dark-rimmed spheres are MF-COOH.

**Supplemental Video 2.** SIVideo2.mp4 — The same sequence as Supplemental Video 1, with the particles colored according to the local area fraction $\rho$ and the local sixfold bond-orientational order parameter $\psi_6$, using the color scheme of Fig. 2 of the main text ($SiO_2$: low density, high density, and crystalline order in green, light blue, and dark blue; MF-COOH: the same three states in yellow, orange, and red). Each frame is labeled with the corresponding value of $\Delta T$. Playback is sped up 20 times with respect to real time.

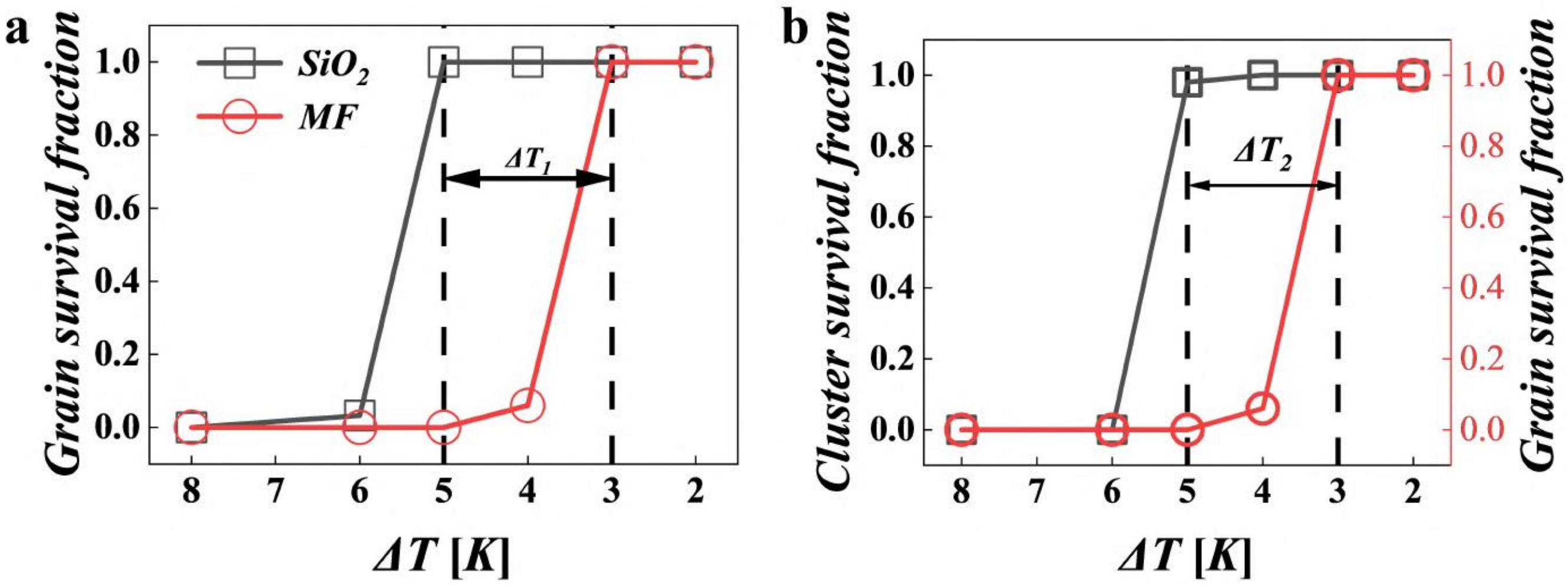

**FIG. A2.** Definitions of $\Delta T_1$ and $\Delta T_2$. (a) Fractions of survival time for $SiO_2$ and MF-COOH crystalline particles at different temperatures. When the fraction of survival time of crystalline particles reaches 1, the corresponding temperature is defined as the crystallization point of that species; the temperature difference between the crystallization points of $SiO_2$ and MF-COOH is defined as $\Delta T_1$. (b) Fractions of survival time for $SiO_2$ crystalline particles and clusters at different temperatures, where black open squares represent the survival time of clusters and red open circles represent the survival time of crystalline particles. When the fraction of survival time of clusters reaches 1, the corresponding temperature is defined as the clustering point; the temperature difference between the crystallization point and the clustering point is defined as $\Delta T_2$.

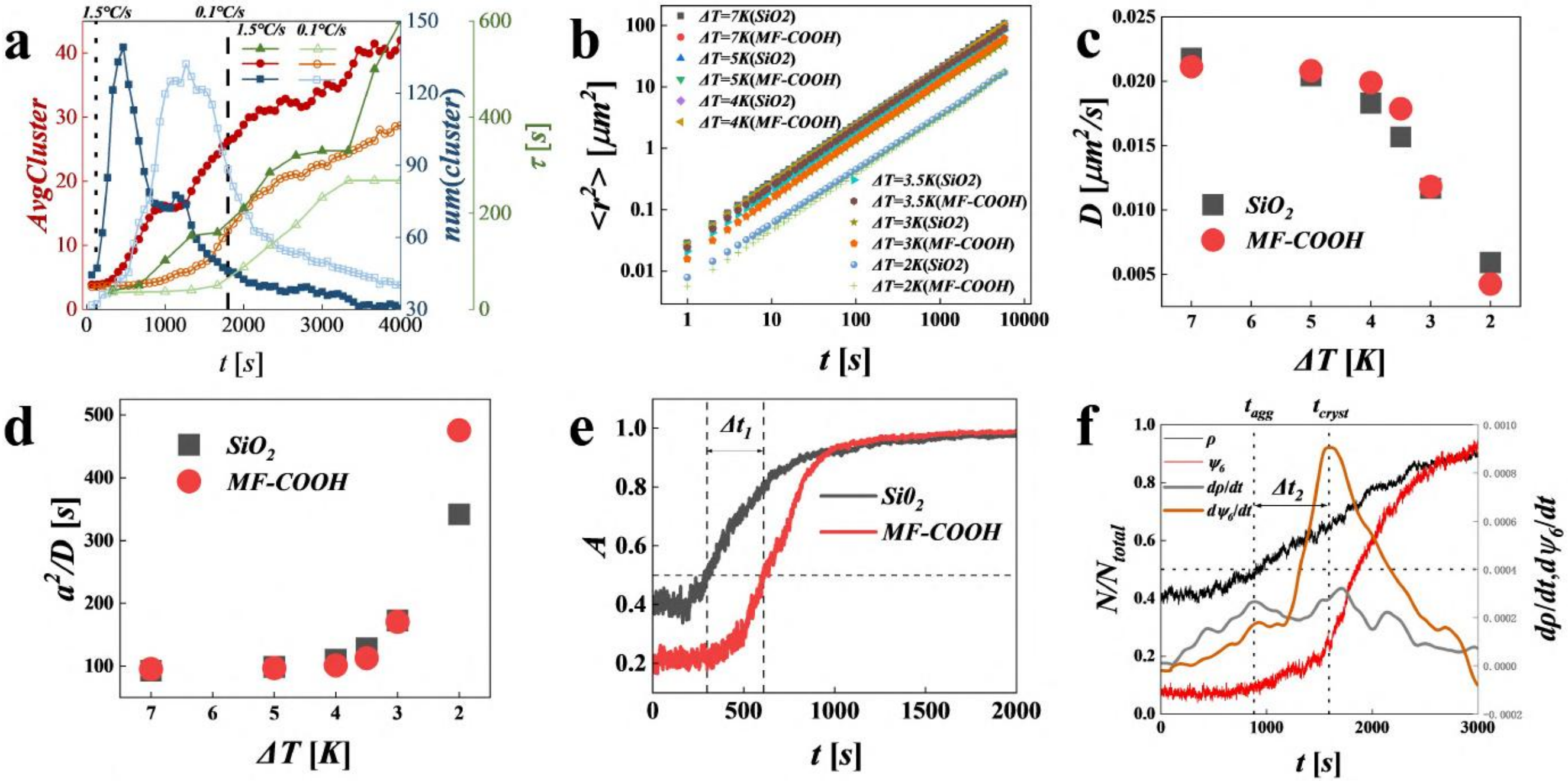

**FIG. A3.** Supplementary aggregation kinetics and definitions of characteristic timescales. (a) Average cluster size $N_{avg}$(cluster), cluster number Num(cluster), and relaxation time $\tau$ as functions of time for MF-COOH particles at 0.1 °C/min (open symbols) and 1.5 °C/min (filled symbols). (b) Mean square displacement (MSD) of $SiO_2$ and MF-COOH particles as a function of lag time t at various $\Delta T$ (from 7 to 2 K). (c) Diffusion coefficients D for $SiO_2$ and MF-COOH as functions of $\Delta T$. (d) Brownian diffusion times $a^2/D$ for the two species as functions of $\Delta T$. (e) Aggregation intensities of $SiO_2$ and MF-COOH as functions of time. The horizontal dashed line marks $A_{agg} = 0.5$. The time difference $\Delta t_1$ is defined as the difference in times at which $SiO_2$ and MF-COOH reach this threshold. (f) Time evolution of the number fractions of particles with local area fraction $\rho > 0.5$ and crystalline order $\psi_6 > 0.8$ (thick lines, left axis), together with their respective time derivatives (thin lines, right axis). The aggregation time $t_{agg}$ and crystallization time $t_{cryst}$ are defined as the times corresponding to the first peaks in the derivative curves of the high-density fraction and of the crystalline fraction, respectively.

**Supplemental Video 3.** SIVideo3.mp4 — Side-byside comparison of the two quenching protocols for the $n_{SiO2}:n_{MF-COOH} = 1:1$ mixture with area fraction 0.45: slow quenching at 0.1 ℃/min in the left panel (Fig. 3a of the main text) and rapid quenching at 1.5 ℃/min in the right panel (Fig. 3b of the main text). The two recordings are played in parallel, each panel labeled with its own quench rate and separated by a vertical divider. Blue particles track the formation of a $SiO_2$ cluster and red particles track the formation of an MF-COOH cluster. At 0.1 ℃/min, dense liquid-like clusters form first and then crystallize from the interior outward; at 1.5 ℃/min, small crystallites form locally and subsequently merge. Playback is sped up 200 times with respect to real time.